# Parameter-Efficient Adaptation of SAM-3 for Renal Tubule Segmentation: Cross-Species Generalization and Instance-Level Comparison with nnU-Net

Aryo Zare[a,*], Emil Mededovic[b], Jan-Theile Suhren[c,d], Johannes Stegmaier[e], René H. Tolba[a], Lisa Ernst [a]

*a: Institute for Laboratory Animal Science and Experimental Surgery, Faculty of Medicine, RWTH Aachen University, 52074 Aachen, Germany*
*b: Chair of Imaging and Computer Vision, RWTH Aachen University, 52074 Aachen, Germany*
*c: Department of Pathology, Bundeswehr Central Hospital, 56072 Koblenz, Germany*
*d: Institute of Pathology, RWTH Aachen University Clinics, 52074 Aachen, Germany*
*e: Heinrich Heine University Düsseldorf, Faculty of Mathematics and Natural Sciences, Machine Learning for Medical Data, 40599 Düsseldorf, Germany*

* Corresponding author.
Aryo Zare, Institute for Laboratory Animal Science and Experimental Surgery,
Faculty of Medicine, RWTH Aachen University, Pauwelsstraße 30, 52074 Aachen, Germany.
E-mail address: azare@ukaachen.de

## Abstract

Automated renal tubule segmentation could facilitate quantitative histomorphometry, but robustness across biological domains remains challenging. Whether parameter-efficient adaptation of foundation models can address this challenge remains unclear. We evaluated parameter-efficient adaptation of Segment Anything Model 3 (SAM-3) using Low-Rank Adaptation (LoRA) and compared it with nnU-Net for segmentation of periodic acid–Schiff-stained renal tissue. Models were trained on 76 porcine image crops and evaluated on an independent porcine test set (N=10) and an external human Kidney Precision Medicine Project cohort (N=50). Performance was assessed using pixel-level Dice and Intersection over Union (IoU), instance-level F1, object-count error, and false-positive error profiling. On porcine tissue, LoRA SAM-3 and nnU-Net achieved comparable pixel-level performance (median Dice: 0.932 vs. 0.935) and instance-level F1 (0.836 vs. 0.723; $p=0.2617$). On human tissue, pixel-level performance remained similar (Dice: 0.938 vs. 0.934; $p=0.6254$), whereas LoRA SAM-3 achieved higher instance-level F1 (0.852 vs. 0.735; $p<0.0001$). Error analysis showed comparable partial-overlap errors but fewer zero-overlap false-positive objects with LoRA SAM-3, as nnU-Net generated numerous small stromal false positives that required post-processing size filtering to match LoRA SAM-3’s native instance F1. LoRA adaptation required approximately 1.5 h of training compared with 14 h for nnU-Net, although inference was slower (282 ms vs. 45 ms per 1024×1024-pixel crop). These findings demonstrate comparable regional segmentation accuracy but distinct object-level behavior under cross-species domain shift, supporting parameter-efficient foundation-model adaptation as a promising approach for renal histopathology while motivating further multicenter validation and controlled component ablations.

## Keywords

# 1. Introduction

Renal histopathology remains central to the diagnosis, classification, and investigation of kidney disease, but quantitative assessment of tissue morphology is still constrained by low throughput of manual and semiquantitative assessment and by substantial structural complexity within renal biopsies (Hölscher et al., 2025). Renal tubules occupy a large proportion of the kidney parenchyma and undergo characteristic morphological alterations across acute and chronic injury, including tubular dilation, atrophy, epithelial simplification, and changes in surrounding interstitial tissue (Bouteldja et al., 2021). Reliable delineation of individual tubules can therefore support quantitative assessment of tubular morphology and provide a foundation for downstream spatial and morphometric analyses. Large-scale initiatives such as the Kidney Precision Medicine Project (KPMP) have further emphasized the value of integrating digital pathology with molecular, spatial, and clinical information to characterize healthy and diseased human kidney tissue (de Boer et al., 2021; Lake et al., 2023).

Deep learning has substantially advanced automated segmentation in renal histopathology. Convolutional neural networks (CNN) have been applied to glomeruli, tubules, interstitium, and other renal compartments across experimental and human tissue, demonstrating that automated segmentation can achieve high agreement with human annotations and facilitate quantitative histomorphometry (Bouteldja et al., 2021; Jayapandian et al., 2021). In particular, Bouteldja et al. demonstrated deep-learning-based segmentation and quantification across experimental kidney histopathology, while Jayapandian et al. developed segmentation models for multiple histological structures in the kidney cortex across different stains (Bouteldja et al., 2021; Jayapandian et al., 2021). These studies illustrate the potential of computational pathology to transform renal tissue assessment from predominantly qualitative interpretation toward reproducible quantitative analysis.

Among conventional biomedical segmentation frameworks, nnU-Net has emerged as a particularly strong reference method. Rather than introducing a single fixed architecture, nnU-Net automatically configures preprocessing, network topology, training, and inference according to properties of the target dataset and has demonstrated strong performance across a wide range of biomedical segmentation tasks (Isensee et al., 2021). More recent controlled benchmarking has shown that CNN-based U-Net variants implemented within the nnU-Net framework can remain competitive and sometimes outperform transformer-based models including SwinUNETR, SwinUNETR-V2, nnFormer, and CoTr (Isensee et al., 2024). However, these findings are benchmark- and training-regime-specific, and transformer- or foundation-model segmenters can achieve leading performance in other settings (He et al., 2023; Ma et al., 2024; Wu et al., 2025). We therefore selected nnU-Net as the primary strong, self-configuring task-specific comparator for assessing whether parameter-efficient SAM-3 adaptation could match a rigorously configured supervised pipeline; the unadapted Base SAM-3 with Automatic Mask Generation (AMG) experiment provided a complementary within-family zero-shot reference. Because additional architectures such as UNETR, Swin UNETR, TransUNet, MedSAM, and other adapted foundation models were not experimentally evaluated, the present comparison should not be interpreted as establishing superiority over the broader transformer or foundation-model landscape. Furthermore, nnU-Net’s robustness and limited requirement for manual architecture engineering make it an appropriate benchmark for evaluating newer segmentation paradigms.

Task-specific supervised models are vulnerable to distribution shift, which is particularly relevant in computational pathology, because tissue preparation, staining, scanners, institutions, patient populations, and disease morphology can alter the deployment distribution (Jahanifar et al., 2025). External generalization is therefore an important consideration when evaluating segmentation systems intended for biomedical research or eventual clinical translation. High performance on randomly separated images from a single dataset does not necessarily imply robustness to independent cohorts, and computational-pathology studies increasingly emphasize validation across laboratories, acquisition conditions, and biological populations (Jahanifar et al., 2025). Renal histology presents an additional opportunity to investigate this problem because major anatomical structures are conserved across mammalian species while still exhibiting species-specific morphology and differences related to tissue processing and experimental context. Cross-species evaluation can consequently provide a stringent test of whether a model has learned representations that remain useful beyond the biological domain represented during training.

The emergence of large vision foundation models offers an alternative strategy for addressing such generalization challenges. The Segment Anything Model (SAM) introduced a promptable segmentation framework pretrained on a large and diverse collection of natural images and masks, enabling segmentation of previously unseen visual concepts without conventional task-specific training (Kirillov et al., 2023). Subsequent studies, however, have demonstrated that the zero-shot capabilities of SAM do not transfer uniformly to medical imaging. Performance varies substantially according to modality, target size, boundary definition, and anatomical complexity, with particularly challenging behavior reported for small or densely distributed structures (Huang et al., 2024; Mazurowski et al., 2023). Similar observations have been made in digital pathology, where SAM can identify some prominent tissue structures but may struggle with dense instance segmentation and specialized histological targets without domain adaptation (Deng et al., 2025). These findings suggest that large-scale pretraining alone does not eliminate the need for task-specific adaptation in specialized biomedical domains.

Several approaches have consequently adapted SAM to medical imaging. MedSAM demonstrated that large-scale medical-image adaptation can substantially improve segmentation across heterogeneous imaging modalities and anatomical targets (Ma et al., 2024). More recently, the SAM family has continued to evolve toward richer semantic and instance-level representations; SAM-3 extends the promptable segmentation paradigm toward concept-based detection, segmentation, and tracking (Carion et al., 2026). Such models are attractive for computational pathology because their pretrained representations may provide a flexible starting point for specialized tasks. However, full fine-tuning of large foundation models can be computationally expensive and may be impractical when training datasets are relatively small or when models must be repeatedly adapted to new stains, scanners, tissues, or institutional domains.

Parameter-efficient fine-tuning provides one potential solution. Low-Rank Adaptation (LoRA) freezes the majority of pretrained model parameters while introducing trainable low-rank updates into selected network layers, substantially reducing the number of parameters that must be optimized during adaptation (Hu et al., 2022). Originally developed for large language models, LoRA and related parameter-efficient strategies have subsequently been adopted across vision and medical-imaging applications. This approach is particularly appealing for digital pathology, where domain-specific datasets may be limited and repeated adaptation to new experimental or clinical conditions may be required. Nevertheless, whether parameter-efficient adaptation of a foundation segmenter can match a strong task-specific biomedical segmentation framework, and whether any advantage persists under substantial biological domain shift, remains an important empirical question.

A second challenge concerns how segmentation performance is evaluated. Dice Similarity Coefficient (DSC) and Intersection over Union (IoU) remain widely used because they quantify spatial overlap between predicted and reference foreground regions. However, overlap metrics alone may provide an incomplete representation of performance when the biological unit of interest is an individual anatomical structure. Recent methodological work has emphasized that segmentation metrics should be selected according to the downstream task and that apparently strong overlap scores can coexist with clinically or biologically important errors (Hirling et al., 2024 ; Maier-Hein et al., 2024). For repeated structures such as renal tubules, a model may achieve high global Dice while fragmenting a single tubule into multiple predictions, merging neighboring tubules, missing individual structures, or generating false-positive objects in background tissue. Object- or instance-level evaluation is therefore complementary to conventional pixel-level assessment when segmentation is intended to support tubular counting, morphometry, or structure-specific spatial analysis.

Preservation of structural continuity has similarly motivated topology-aware segmentation objectives. The clDice was introduced as a topology-preserving loss-function for tubular and curvilinear structures by comparing soft skeleton representations of predicted and reference masks (Shit et al., 2021). More recently, TopoLoRA-SAM combined parameter-efficient SAM adaptation with topology-aware supervision for thin-structure segmentation (Khazem, 2027). Importantly, its component analyses suggested that LoRA adaptation represented the principal contributor to performance, whereas topology-aware supervision provided a smaller and weight-sensitive incremental effect (Khazem, 2027). These observations highlight an important methodological distinction: the performance of an adapted foundation model should not automatically be attributed to a particular auxiliary loss unless adaptation and loss design are evaluated independently.

Computational efficiency represents an additional consideration when comparing foundation models with conventional segmentation networks. Foundation models may carry greater inference overhead because of their larger architectures, whereas parameter-efficient adaptation can substantially reduce the computational burden of task-specific training (Hu et al., 2022). Conversely, highly optimized convolutional frameworks such as nnU-Net may require longer task-specific optimization but provide efficient inference once deployed (Isensee et al., 2021). The practical value of either strategy may therefore depend not only on segmentation accuracy but also on the balance between adaptation frequency and inference volume. This trade-off is particularly relevant in research environments in which models may require repeated adaptation to new experimental cohorts, staining protocols, or acquisition conditions.

Against this background, the present study investigated parameter-efficient adaptation of SAM-3 for renal tubular segmentation and compared it with nnU-Net under both in-domain and cross-domain conditions. Periodic acid–Schiff (PAS)-stained porcine renal tissue was used for model development and internal evaluation, while an independently curated PAS-stained human biopsy cohort from KPMP was reserved for external cross-species testing. In addition to conventional pixel-level Dice and IoU, performance was evaluated using instance-level F1 and object-count error, followed by targeted decomposition of false-positive predictions into partial-overlap errors and zero-overlap contextual false positives. The unadapted SAM-3 model was additionally evaluated to assess the extent to which task-specific adaptation was required. Finally, training and inference times were compared to characterize the computational trade-off between parameter-efficient foundation-model adaptation and a conventional self-configuring segmentation framework.

We hypothesized that LoRA adaptation would enable SAM-3 to learn renal tubular morphology from a relatively limited task-specific dataset while retaining representations capable of transferring to human tissue. Rather than assuming that comparable pixel overlap necessarily reflects comparable biological segmentation behavior, we further hypothesized that differences between architectures would become more apparent at the instance level under domain shift. Accordingly, the study was designed to address three related questions: **(i)** whether a LoRA-adapted foundation segmenter can achieve segmentation accuracy comparable to nnU-Net on in-domain renal histology; **(ii)** whether the two approaches differ in object-level robustness when transferred from porcine training data to human clinical biopsy tissue; and **(iii)** how their respective training and inference costs influence the practical trade-off between rapid model adaptation and high-throughput deployment.

## 2. Materials and Methods

### *2.1. Data Extraction and Cleaning*

To evaluate the models on both in-domain validation and out-of-domain cross-species generalization, two distinct datasets of PAS stained renal biopsies were curated:

**In-Domain Porcine Cohort:** A primary dataset of PAS-stained porcine renal biopsy whole-slide images (WSIs) was aggregated from internal laboratory repositories. Archived PAS-stained renal tissue was available from female German landrace pigs (Heinrich Genetics, Heinsberg, Germany)(full ethics statement below). Slides were digitized using a Leica Aperio scanner at 40× magnification (0.252 μm/pixel). All available PAS-stained kidney WSIs meeting predefined image-quality criteria were considered eligible. Slides showing severe tissue artefacts, incomplete tissue sections, or scanning failures were excluded prior to annotation and model training. The number of available porcine kidney WSIs was determined by the availability of high-quality annotated specimens. No formal prospective power calculation was performed because this study was designed as a methodological proof-of-concept investigation.

**Out-of-Domain Human Clinical Cohort (KPMP):** To assess model robustness against severe domain shifts, human needle-core biopsy WSIs were programmatically queried and downloaded via API from the KPMP open-access repository. The repository metadata was strictly filtered to isolate only PAS-stained tissues scanned at an equivalent 40× magnification (0.252 μm/pixel) across various multi-center platforms. To maximize biological variance and completely eliminate intra-patient bias, rigorous patient-level deduplication was performed prior to extraction, ensuring that the randomly sampled WSIs represented completely unique human participants.

### *2.2. Dataset Preprocessing and Ground-Truth (GT) Curation*

Following WSI aggregation, regions of interest were extracted from both cohorts. For the porcine cohort, exactly two distinct, tubule-rich representative ROIs were manually selected from each of the 48 WSIs to capture maximal cortical variance. All ROIs were extracted as uncompressed 1024×1024 pixel image crops to preserve high-fidelity cellular morphology.

To establish a ground truth for model evaluation, all renal tubules within the extracted crops were manually annotated by a medically trained investigator using the QuPath digital pathology software (version 0.7.0). Annotation followed a predefined set of morphological criteria: both proximal and distal tubules were included; the annotation boundary was placed at the tubular basement membrane; tubules showing injury-related changes were included; and structures truncated at the crop border were annotated only where tubular identity remained unambiguous, for example where a lumen was still visible. The resulting spatial geometries were exported as GeoJSON Feature-Collections.

Because manual digital segmentation of highly tortuous structures can occasionally necessitate pausing and restarting an annotation path, this process naturally resulted in minor topological fragmentation (i.e., single biological tubules represented by multiple, slightly overlapping polygon fragments). To correct this and ensure structural continuity for instance-level evaluation, a custom Python pipeline was engineered to rasterize the GeoJSON polygons into distinct binary masks at full native spatial resolution **(**1024×1024 pixels**)**. A spatial adjacency matrix was then constructed to detect any pixel-level overlap (intersection $>0$ pixels) between all generated masks. A connected-component analysis was subsequently applied to fuse any overlapping structural fragments via logical OR operations, effectively reconstructing single, continuous biological instances.

To prevent data leakage during network training, the curated porcine dataset was strictly partitioned at the WSI level. Crops were randomly divided into a Training cohort (N=76 crops), an internal Validation cohort (N=10), and an isolated Test cohort (N=10). Randomisation was performed at the animal level to prevent information leakage between datasets. The human KPMP dataset (N=50 crops) was entirely sequestered as an external out-of-domain test cohort. Finally, pixel areas were calculated for all fused masks, and the complete datasets were serialized into the standardized MS COCO JSON format.

Inter-Observer Agreement (IOA) Protocol: To validate the reliability of the ground-truth annotations and establish a human performance benchmark, a blinded IOA study was conducted. A pathology resident trained in renal histology performed a second independent manual annotation, delineating all tubular boundaries in QuPath across a representative subset of N=20 image crops (33% of all evaluated crops), comprising the entire in-domain porcine test set (N=10) and a random sample of the out-of-domain human KPMP cohort (N=10). Both raters applied the morphological criteria defined above, without access to the other's annotations or model predictions. Inter-observer concordance was quantified using pixel-level Global DICE score & Global IoU.

### *2.3. Baseline Convolutional Framework (nnU-Net)*

To establish a strong self-configuring biomedical segmentation baseline, the dataset was processed using the self-configuring nnU-Net framework (version 2)(Isensee et al., 2021). The standard MS COCO dataset was transformed into the strict hierarchical directory structure required by nnU-Net. Because standard nnU-Net pipelines default to randomized cross-validation, risking data leakage between crops originating from the same WSI, a custom splits configuration (custom_splits_final.json) was generated to enforce the predefined 76-crop training and 10-crop internal validation partitions.

The automated dataset planning and preprocessing pipeline was executed to verify dataset integrity, perform empirical intensity normalization, and extract dataset fingerprints *[nnU-Net v2 command nnUNetv2_plan_and_preprocess]*. Following preprocessing, the 2D configuration of the nnU-Net architecture was trained from scratch. True to the framework's self-configuring design, no manual hyperparameter tuning was performed; the network was optimized using its default combined Dice and Cross-Entropy loss function. Training was conducted over the framework's standard 1,000-epoch schedule. Due to the high computational demands of the fully convolutional sliding-window architecture, the training process required approximately 14 hours of dedicated GPU compute on a single NVIDIA RTX Pro 5000 Blackwell Generation laptop GPU (24GB VRAM). Upon model convergence, batch inference (nnUNetv2_predict) was executed to generate binary segmentation masks for both the isolated in-domain porcine test cohort (N=10) and the out-of-domain human KPMP test cohort (N=50). Because nnU-Net natively generates pixel-level semantic binary masks rather than discrete object instances, individual tubular predictions were extracted via 2D connected-component labeling (scipy.ndimage.label). To prevent isolated few-pixel boundary artifacts ("pixel dust") from artificially inflating object counts, contiguous components smaller than 100 pixels ($\approx 6.35\ \mu m^2$ at 0.252 μm/pixel, smaller than a single epithelial cell nucleus) were discarded prior to baseline instance-level evaluation.

### *2.4. Task-Specific Adaptation of Foundation Model (LoRA SAM-3)*

To evaluate the efficacy of parameter-efficient fine-tuning on foundation models for pathology workflows, the Segment Anything Model 3 (SAM-3) was utilized. Because training the massive Vision Transformer backbone from scratch is computationally prohibitive, LoRA was employed. The adaptation framework was built upon an open-source SAM-3 LoRA implementation (https://github.com/Sompote/sam3_lora (AI Research Group KMUTT, 2026; Malaisree et al., 2026)) and was extended for digital pathology applications in our forked repository (https://github.com/Aryo-Zare/SAM3-Medical-LoRA; commit hash: f131db4). LoRA configuration was retained unchanged (Supplementary Table_1). To tailor the model to the spatial distributions of renal tubules, the standard loss was replaced with a custom composite loss:

$$L_{\text{total}}=L_{\text{Focal}}+0.6\cdot L_{\text{Dice}}+0.4\cdot L_{\text{Halo}}$$

This composite function comprises three distinct penalties:

**Focal Loss:** Computed as Binary Cross-Entropy (BCE) scaled by $\alpha=0.25$ and $\gamma=2.0$ (formulated as $0.25\cdot(1-p_t)^2\cdot \text{BCE}$, where $p_t=\exp(-\text{BCE})$) to penalize highly uncertain boundary pixels. This focal formulation was retained from the base SAM3_LoRA implementation.

**Dice Loss:** Standard soft Dice was utilized to preserve regional area and epithelial thickness.

**Iterative Dilation Overlap Regularizer ($L_{\text{Halo}}$):** To penalize false positives within the immediate spatial vicinity of true tubules, a dilated overlap regularizer was introduced. This term utilizes iterative spatial max-pooling (max_pool2d with kernel=3, stride=1, padding=1, iterated 5 times) to perform a soft morphological dilation on both the predicted and ground-truth masks. A Dice-like overlap penalty is then computed on these heavily dilated spatial "halos." To ensure stable backpropagation, a spatial tensor threshold is enforced: this term is only calculated when spatial dimensions exceed $32\times 32$ pixels; otherwise, the term is disabled via a zero-fallback (e.g., when processing sub-dimensional point prompts).

The 0.6/0.4 weighting between the standard Dice and the Dilation Regularizer was fixed after a brief pilot run (30 epochs) on the validation split demonstrating its empirical efficacy; it was not further tuned to explicitly avoid overfitting to the small validation set.

The LoRA-adapted SAM-3 framework was trained using the identical 76-crop in-domain porcine dataset utilized by the CNN baseline. The network was optimized using the AdamW optimizer (weight decay = 0.01) with a cosine learning rate scheduler, an initial learning rate of $2\times 10^{-5}$, and 50 linear warmup steps. Training was conducted over 50 epochs using a batch size of 1 with 8 gradient accumulation steps (resulting in an effective batch size of 8). Execution was performed on the same GPU as training via nnU-net, utilizing mixed-precision (bf16) training. By optimizing only a highly compressed subset of the parameter space, the LoRA model achieved robust convergence in approximately 1.5 hours, representing a nearly 90% reduction in computational training overhead compared to the fully convolutional nnU-Net baseline.

### *2.5. Benchmarking and Inference Protocols*

To rigorously benchmark the computational efficiency and zero-shot capabilities of foundation models against fully trained CNNs, automated inference pipelines were developed to extract and serialize segmentation masks from both SAM-3 architectures.

**Zero-Shot Text-Prompted Baseline (Base SAM-3):** To determine if the unadapted foundation model possessed inherent zero-shot semantic understanding of specialized histological structures, the frozen SAM-3 backbone was initially evaluated using the FindQueryLoaded API with the explicit text prompt "tubule". This test established whether explicit fine-tuning was fundamentally necessary, or if the base model could identify tubules purely from its generalized pretraining (Supplementary Figure 1).

**Zero-Shot Automated Baseline (Base SAM-3 AMG):** Because the base model lacked the domain-specific vocabulary to execute targeted text queries, its native structural recognition limits were evaluated using the Automatic Mask Generation (AMG) pipeline on the in-domain porcine test cohort ($N=10$). The grid-search parameters were optimized to aggressively sample the high-resolution tissue spaces, utilizing 128 points-per-side processed in batches of 128. To balance recall against structural fragmentation, internal quality thresholds were defined (with thresholds $\tau_{\text{IoU}}=0.60$ for predicted IoU, $\tau_{\text{stab}}=0.65$ for stability score, and $\tau_{\text{NMS}}=0.85$ for crop NMS). Because blind AMG processing natively detects non-biological background noise, a custom post-processing spatial filter was applied to the outputs. Masks smaller than 5,000 pixels or larger than 30% of the total image area were rejected as artifactual. Finally, a custom Non-Maximum Suppression routine was employed to drop duplicate instances exhibiting an IoU overlap greater than 0.20 with previously approved structures.

**Fine-Tuned Inference (LoRA SAM-3):** The LoRA-adapted model was evaluated across both the in-domain porcine test cohort ($N=10$) and the out-of-domain human KPMP test cohort ($N=50$). To satisfy the architectural requirements of the SAM-3 prompt encoder, inference was executed using the FindQueryLoaded API with a nominal text prompt. Crucially, empirical testing confirmed that the LoRA adaptation deeply embedded the target biological semantics into the network weights, rendering the model effectively prompt-invariant (i.e., the network accurately extracted renal tubules regardless of the specific text string provided). Standard Non-Maximum Suppression algorithms were applied to the raw model logits (probability threshold $=0.3$, NMS IoU threshold $=0.7$) to refine object boundaries, after which the resulting tensors were upsampled and converted into strict boolean masks.

To evaluate deployment viability in clinical workflows, end-to-end inference latency for the LoRA SAM-3 model was formally timed on the same single GPU. Generating exhaustive biological segmentations across the WSI crops averaged approximately 0.28 seconds per $1024 \times 1024$ pixel image. All predictions across all models were serialized as binary matrices and saved locally for independent statistical evaluation.

### *2.6. Evaluation Metrics and Error Categorization*

Standard segmentation benchmarks heavily favor pixel-level accuracy, which frequently masks critical object-level structural failures (e.g., tubule fragmentation or hallucination) in digital pathology. Consequently, model performance was evaluated across two distinct hierarchical tiers:

**Pixel-Level Metrics:** Global DSC and IoU were calculated by aggregating all predicted and ground-truth pixels across the boolean matrices of each image.

**Instance-Level Metrics:** To evaluate topological continuity and distinct biological structures, an Instance-Level F1-score was calculated. A predicted mask was rigorously defined as a True Positive (TP) only if it achieved an overlap of $\text{IoU} \geq 0.5$ with a ground-truth tubule. Absolute Object Count Error ($|\text{Predicted-Ground Truth}|$) was utilized to measure per-image detection fidelity.

To definitively isolate the mechanistic failures penalizing instance-level accuracy between architectures, a custom diagnostic algorithm was engineered to categorize every False Positive (FP) generated across the test cohorts. Unmatched predicted objects were strictly partitioned into two categories by constructing an adjacency matrix against the ground truth:

**Partial Overlap Errors (Fragmentation or Insufficient Masking):** Predicted masks that exhibited partial intersection with a ground-truth tubule (overlap $>0\%$), but were disqualified as a True Positive. This category captures true structural fragmentation (where a secondary mask claims a piece of an already-detected tubule) as well as low-quality predictions that failed to meet the $IoU \geq 0.5$ threshold.

**Contextual Hallucinations:** Predicted masks exhibiting absolute zero pixel overlap ($IoU=0$) with any ground-truth structure, representing pure background tissue misclassified by the network. To further characterize the spatial scale of zero-overlap false positives relative to true biological structures, the pixel areas (and corresponding physical areas in $\mu m^2$) of all unmatched zero-overlap predictions were quantified and compared against the size distribution of annotated ground-truth tubules using two-sided Mann–Whitney U tests (object level) and paired Wilcoxon signed-rank tests (total hallucinated area per crop). Finally, to evaluate whether instance-level performance differences were sensitive to post-processing size thresholds, a symmetric sensitivity analysis was conducted by sweeping the minimum object-area cutoff from the baseline 100 pixels up to 15,000 pixels across both models.

### *2.7. Statistical Analysis*

All data parsing, array operations, and metric calculations were executed in Python using NumPy, SciPy, and Pandas. Given the non-normal distribution of the segmentation metrics across the evaluation cohorts, non-parametric statistical testing was employed. Two-sided Wilcoxon signed-rank tests were utilized for all paired crop-level comparisons between the LoRA SAM-3, nnU-Net, and Base SAM-3 AMG outputs. Because the in-domain porcine test cohort comprised $N=10$ crops extracted across 5 independent WSIs (2 crops per slide), clustered Wilcoxon signed-rank tests (Rosner–Glynn–Lee method (Rosner et al., 2006)) and slide-level linear mixed-effects comparisons accounting for within-slide correlation were additionally performed to verify that slide-level clustering did not alter statistical inferences. For the multi-threshold post-processing sensitivity sweep (Figure 7C), both unadjusted paired Wilcoxon *p*-values and Holm–Bonferroni step-down adjusted *p*-values ($p_{\text{Holm}}$) were evaluated. A threshold of $p<0.05$ was considered statistically significant.

## 3. Results

### *3.1. Inter-Observer Reliability Benchmark*

Across the in-domain porcine test cohort ($N=10$), independent human raters demonstrated high spatial concordance, achieving a mean pixel-level global Dice-score of 0.89, and a global IoU of 0.81. Similarly, on the out-of-domain human KPMP subset ($N=10$), IOA yielded a mean global Dice-score of 0.91 and a global IoU of 0.83.

### *3.2. In-Domain Benchmarking and Zero-Shot Limitations*

To evaluate the generalization boundaries of unadapted foundation models in medical imaging, the frozen Base SAM-3 architecture was first evaluated on the isolated $N=10$ porcine test cohort. Contextual prompting via text queries (e.g., “tubule”) resulted in a complete semantic failure, yielding disorganized, non-biological pixel distributions across the tissue spaces (Supplementary Figure 1). When evaluated using the AMG pipeline without text constraints, the base model partially extracted structural edges but suffered severe topological fragmentation, dividing single continuous tubules into disparate, overlapping instances, and also missig many instances (Figure 1). As AMG pipeline’s selection is not restricted to tubular structures, to calculate fair pixel-level metrics, each ground-truth tubule was matched to the single overlapping AMG mask that fitted it best, to deliver the ‘best-match’ DICE or IoU. Base SAM-3 AMG pipeline yielded a poor performance (median Instance-Level F1-score of 0.250, best-match DSC: 0.544; best-match IoU: 0.373) on the in-domain data compared with LoRA SAM-3 (Instance F1: 0.836; best-match DSC: 0.963; Best-Match IoU: 0.929); crop-level Wilcoxon $p=0.0020$ and slide-clustered Wilcoxon $p \leq 0.0345$ for all three metrics (Figure 2). This confirms that native foundation models lack the histological domain vocabulary required for clinical-grade spatial analysis.

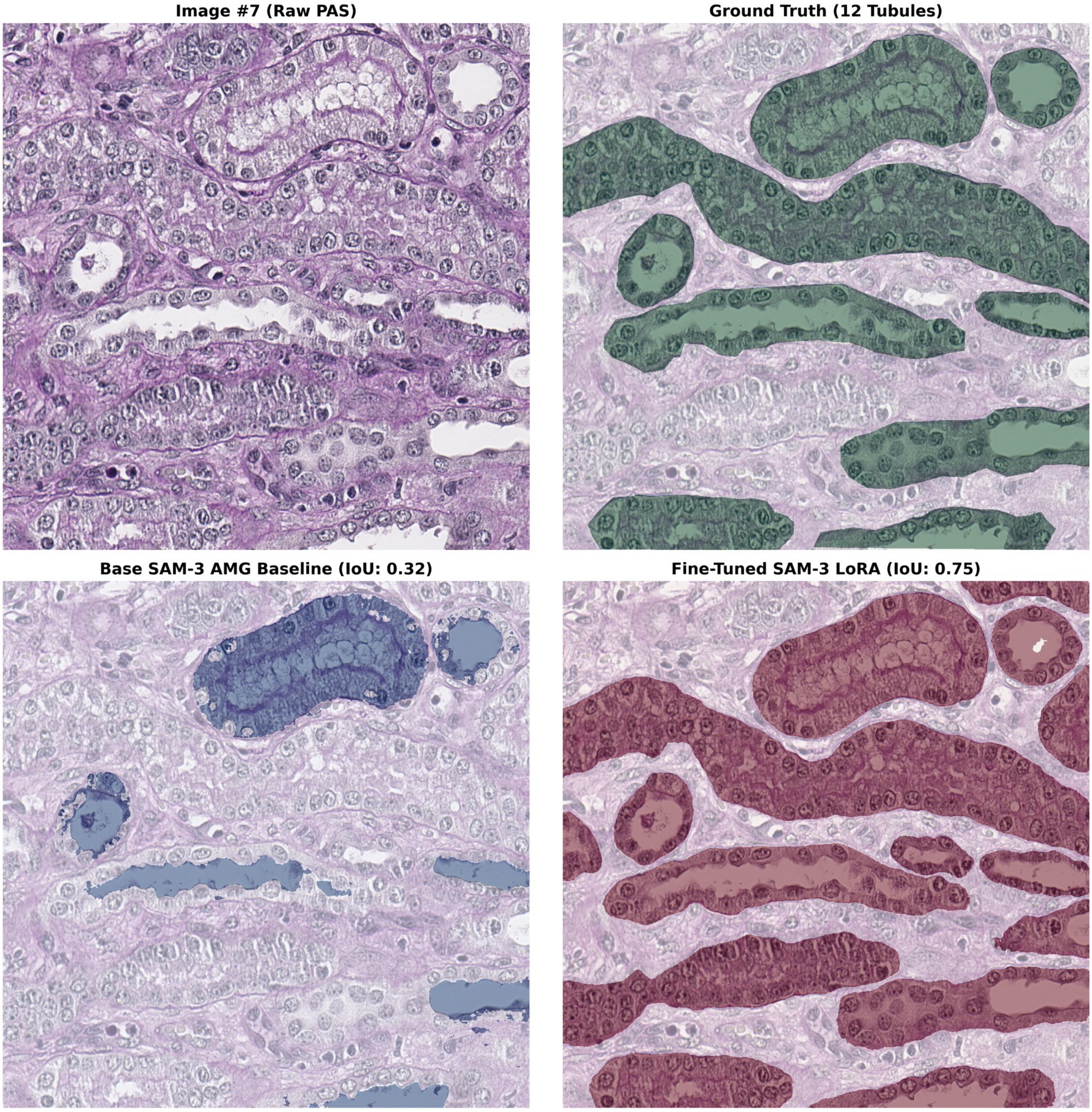

**Figure 1. Zero-shot foundation model limitations on in-domain porcine renal histology.** Representative comparisons of tubule segmentation on porcine test tissue (N=10 crops). Panels show the raw Periodic acid–Schiff (PAS) image, the human-curated ground truth, the zero-shot Base SAM-3 with Automatic Mask Generation (AMG), and the LoRA-adapted SAM-3 outputs. While the unadapted Base SAM-3 AMG pipeline captured some structural edges, it suffered from severe topological fragmentation, artificially breaking continuous tubular structures into multiple smaller instances and frequently missing target bounds. In contrast, the LoRA-adapted SAM-3 successfully preserved topological continuity and achieved high-fidelity object detection following task-specific fine-tuning.

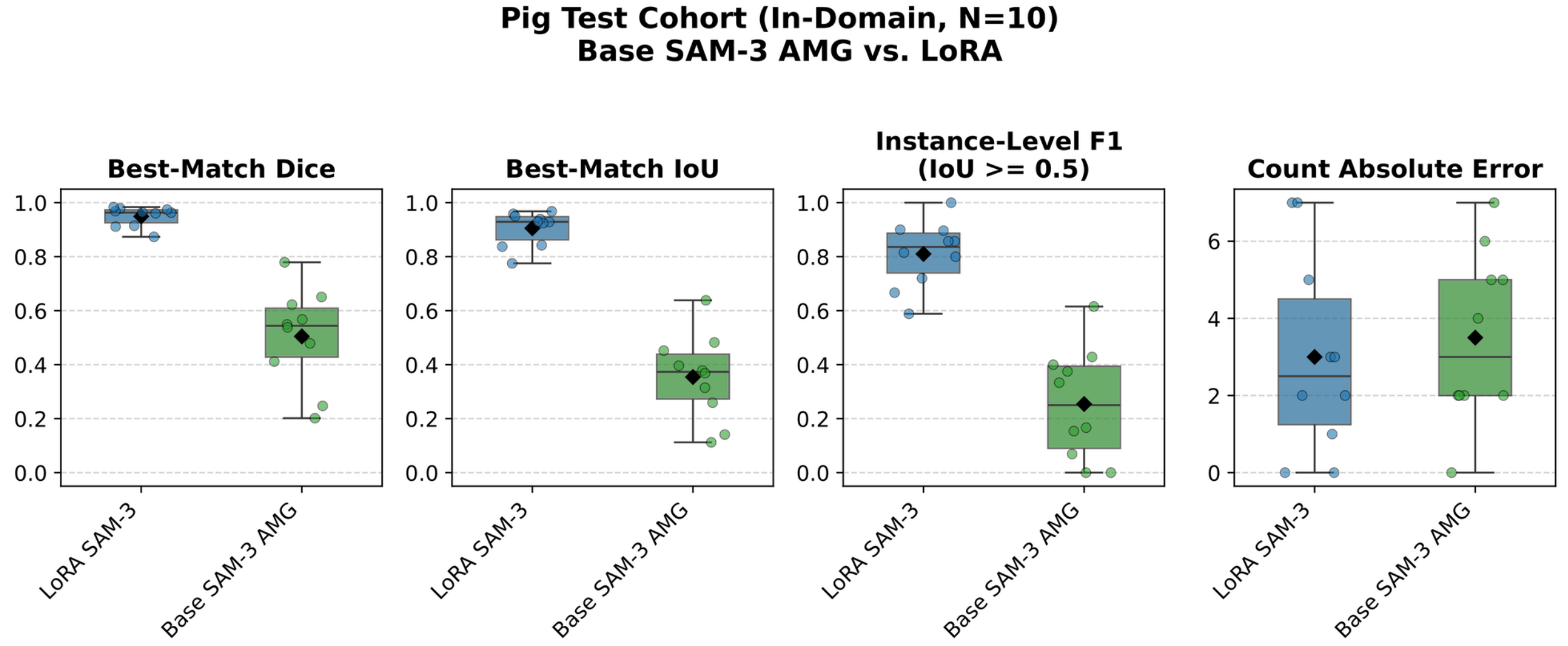

**Figure 2. Quantitative evaluation of zero-shot versus task-adapted foundation models on in-domain porcine tissue.** Boxplots comparing the segmentation performance of the frozen Base SAM-3 model (using Automatic Mask Generation, AMG) and the LoRA-adapted SAM-3 on the porcine test cohort (N=10 crops across 5 independent porcine WSIs). The unadapted Base SAM-3 AMG pipeline yielded poor median Instance-Level F1 (0.250), best-match Dice (0.544), and best-match IoU (0.373). LoRA adaptation significantly improved all metrics (Instance F1: 0.836; DSC: 0.963; IoU: 0.929; clustered Wilcoxon $p \leq 0.0345$ for all metrics), demonstrating that native foundation models require task-specific fine-tuning for histological analysis.

Following task-specific fine-tuning, both the LoRA-adapted SAM-3 model and the CNN baseline (nnU-Net), trained and validated on the same $N=76$ training and $N=10$ validation sets, were evaluated on the same $N=10$ porcine test cohort (Figure 3). On this familiar, in-domain dataset, both supervised architectures achieved exceptional and comparable pixel-level segmentation accuracy. The nnU-Net baseline achieved a median Global DSC of 0.935 and a median IoU of 0.878 (Figure 4). LoRA SAM-3 model mirrored this performance, achieving a median DSC of 0.932 and a median IoU of 0.872 (Figure 4). Paired Wilcoxon signed-rank tests confirmed no statistically significant differences between the models at the pixel level, both before and after accounting for slide-level clustering (DSC: $p=1.000$, $p_{\text{clustered}}=0.9647$; IoU: $p=0.8457$, $p_{\text{clustered}}=0.8256$).

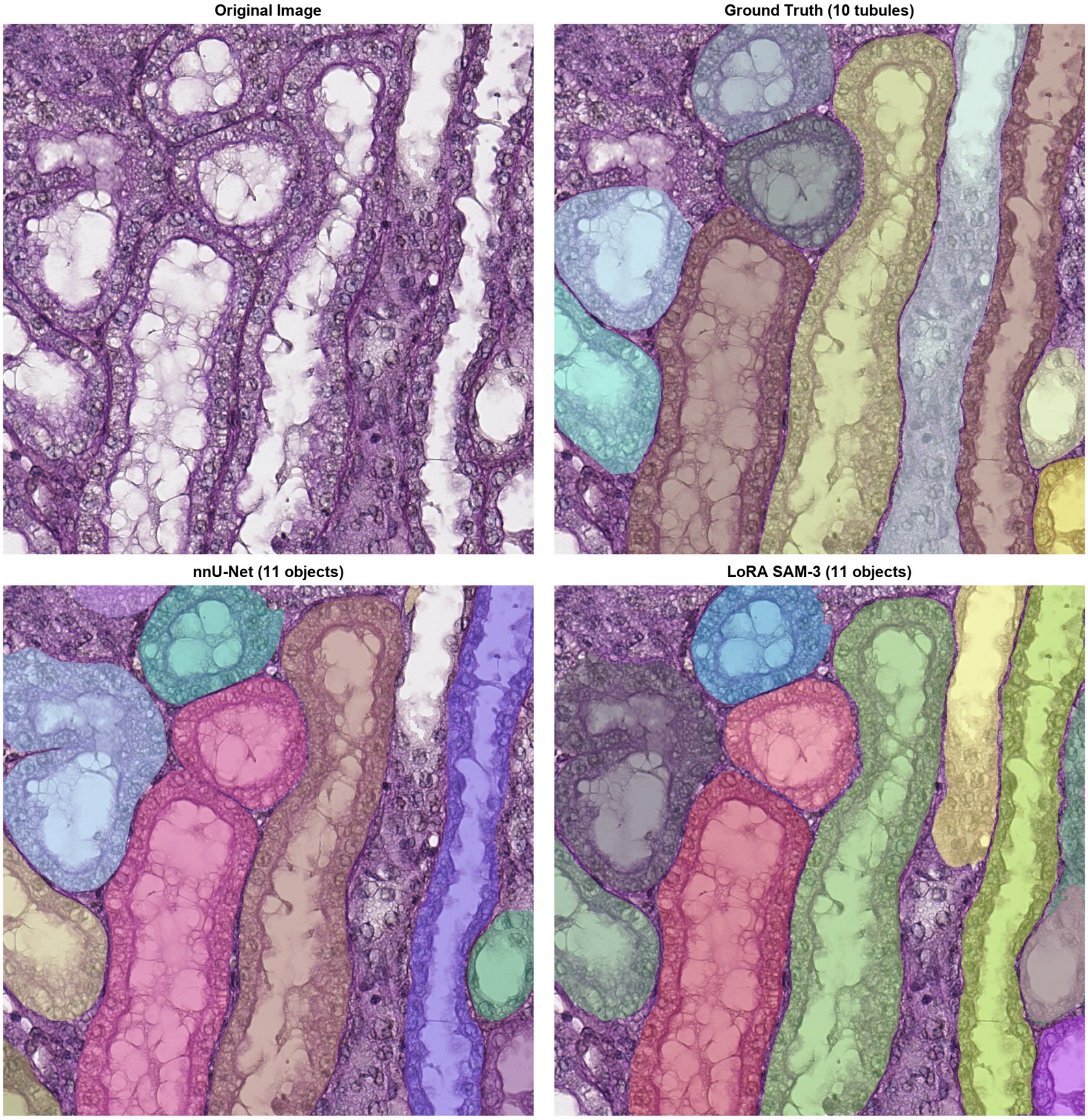

**Figure 3. Qualitative comparison of nnU-Net and LoRA SAM-3 on in-domain porcine renal histology.** Representative segmentation masks generated by the fully convolutional baseline (nnU-Net) and the parameter-efficient foundation model (LoRA SAM-3) evaluated on the isolated porcine test set. Both supervised architectures successfully maintained topological integrity and achieved highly concordant spatial overlap with the human-curated ground truth on familiar, in-domain tissue.

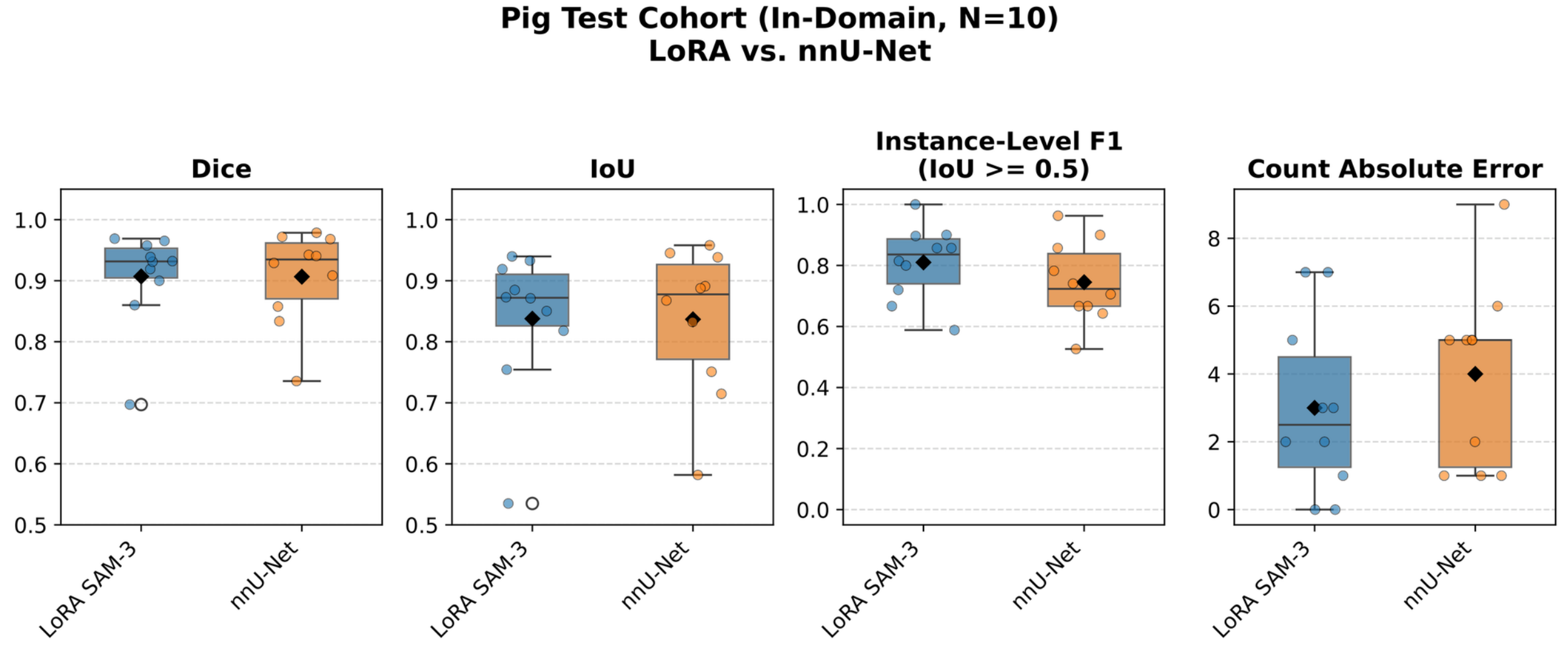

**Figure 4. Quantitative benchmarking of nnU-Net and LoRA SAM-3 on in-domain porcine tissue.** Boxplots illustrating pixel-level and instance-level performance on the porcine test cohort ($N=10$ crops across 5 independent porcine WSIs). Both models achieved comparable pixel-level segmentation accuracy (median Global DSC: 0.935 vs. 0.932, $p=1.000$; IoU: 0.878 vs. 0.872, $p=0.8457$). Instance-level F1 (0.723 vs. 0.836, $p=0.2617$) and Absolute Object Count Error (5.0 vs. 2.5 errors/image, $p=0.3438$) were also comparable, confirming that both architectures master in-domain morphological representations with high fidelity. (For instance-level metrics, nnU-Net binary masks were extracted using a standard $\geq 100$-pixel minimum-area filter to remove small-pixel artifacts, whereas LoRA SAM-3 utilized native instance outputs without size filtering).

Furthermore, both models successfully maintained topological integrity on the in-domain tissue, with LoRA SAM-3 yielding a median Instance-Level F1-score of 0.836 compared to nnU-Net’s 0.723 ($p=0.2617$, $p_{\text{clustered}}=0.2819$). The median Absolute Object Count Error was low for both architectures (LoRA: 2.5 errors/image; nnU-Net: 5.0 errors/image, $p=0.3438$, $p_{\text{clustered}}=0.2719$), demonstrating that both parameter-efficient transformer adaptations and fully convolutional networks can master in-domain morphological representations with high fidelity.

### ***3.3. Out-of-Domain Cross-Species Generalization***

To rigorously test algorithmic robustness against severe clinical domain shifts, both supervised models were evaluated on the sequestered, out-of-domain human clinical cohort (KPMP, N=50 WSI crops)(Figure 5).

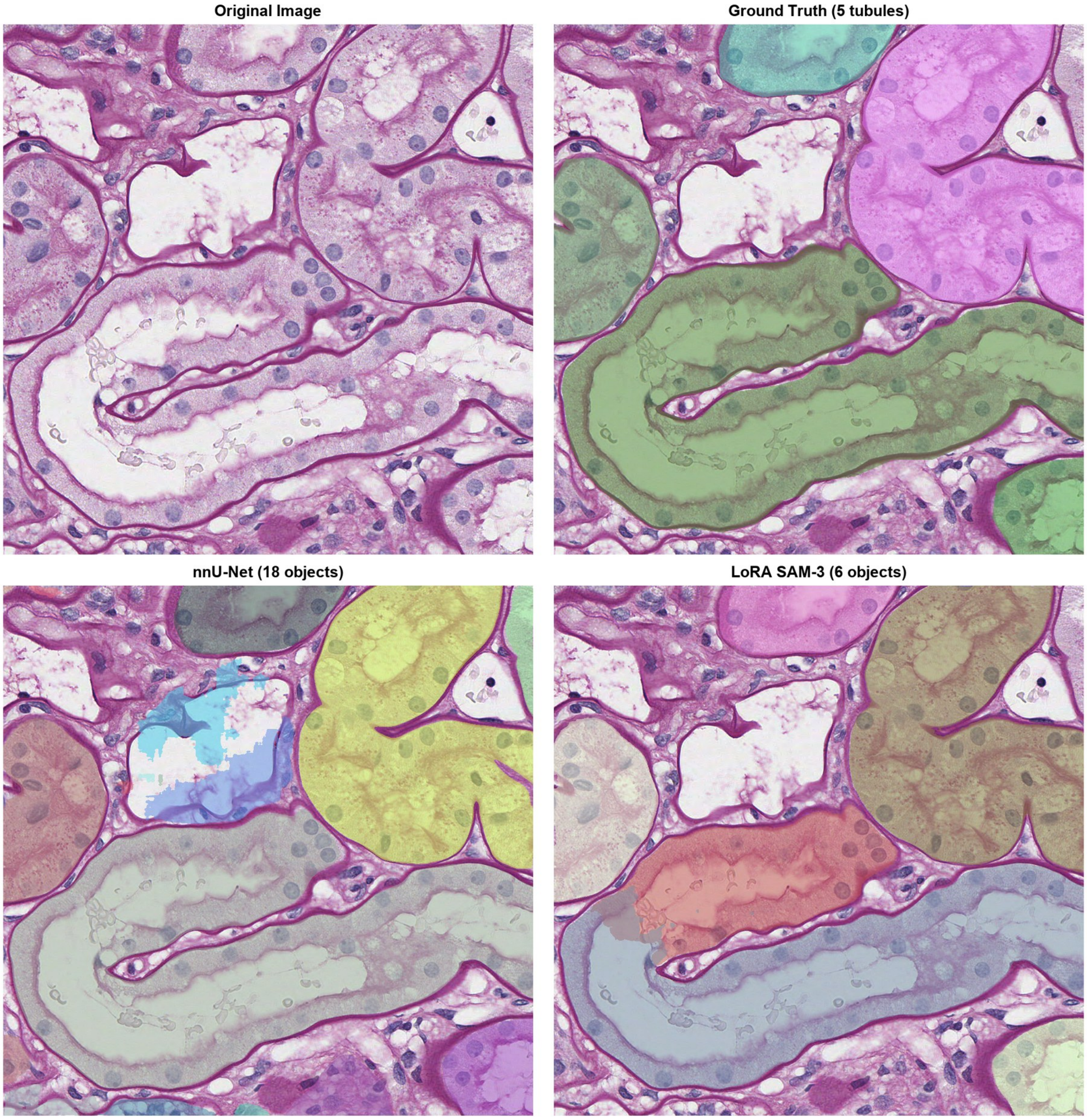

**Figure 5. Algorithmic robustness and instance-level comparison under cross-species domain shift.** Qualitative comparison of nnU-Net versus LoRA SAM-3 on the out-of-domain human Kidney Precision Medicine Project (KPMP) cohort (N=50 crops). Panels display the raw human PAS biopsy image, ground truth annotations, the nnU-Net baseline, and the LoRA SAM-3 prediction. Both models maintained high pixel-level agreement, but their object-level behaviors diverged significantly. The fully convolutional nnU-Net baseline exhibited vulnerability to unfamiliar background textures, generating numerous pure contextual hallucinations (false positives) in the stroma. LoRA SAM-3 heavily suppressed these background hallucinations.

Despite the cross-species variance and differing multi-center scanning hardware, both networks successfully maintained high global pixel-level metrics. The nnU-Net baseline yielded a median Global DSC of 0.934 and a median Global IoU of 0.876 (Figure 6). The LoRA SAM-3 framework demonstrated comparable pixel parity, achieving a median DSC of 0.938 and a median IoU of 0.883 (Figure 6). Wilcoxon signed-rank tests confirmed that the variations in raw pixel classifications between the two models on the out-of-domain data were not statistically significant (DSC: $p=0.6254$; IoU: $p=0.5721$).

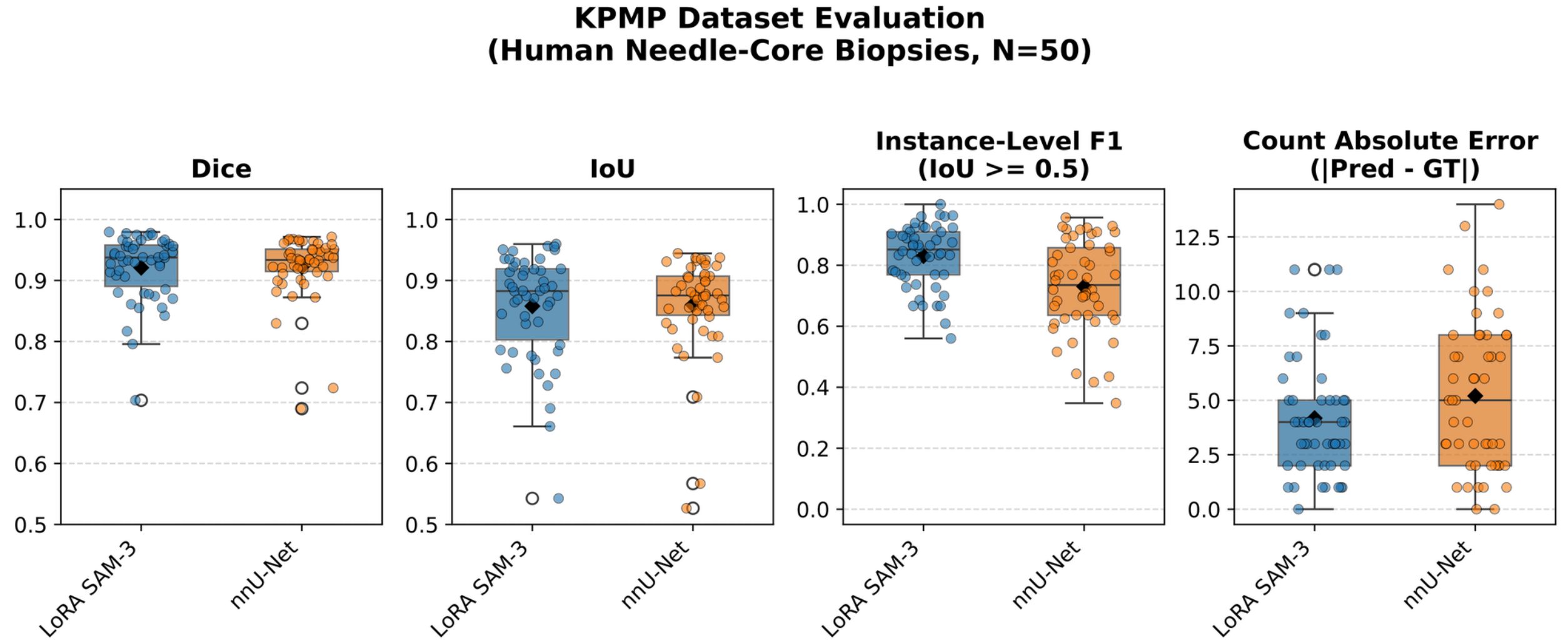

**Figure 6. Quantitative evaluation of cross-species generalization on the out-of-domain human KPMP cohort.** Boxplots detailing model performance on human clinical biopsy crops (N=50 crops across 50 unique patient WSIs). While pixel-level metrics remained high and comparable between models (median DSC: 0.934 for nnU-Net vs. 0.938 for LoRA SAM-3, $p=0.6254$; median IoU: 0.876 vs. 0.883, $p=0.5721$), structural object detection diverged significantly. LoRA SAM-3 achieved a significantly higher Instance-Level F1-score (0.852) compared to nnU-Net (0.735) ($p<0.0001$), demonstrating superior spatial generalization for discrete object extraction in out-of-domain clinical scenarios. (For instance-level metrics, nnU-Net binary masks were extracted using a standard $\geq 100$-pixel minimum-area filter to remove small-pixel artifacts, whereas LoRA SAM-3 utilized native instance outputs without size filtering).

However, the evaluation of distinct biological entities via instance-level metrics revealed a severe divergence in network robustness. While nnU-Net’s pixel metrics remained high, its structural object detection degraded significantly on the unfamiliar human tissue, dropping to a median Instance-Level F1-score of 0.735. In contrast, the LoRA SAM-3 model successfully preserved topological continuity across the domain shift, achieving a median Instance-Level F1-score of 0.852. This performance gap was highly statistically significant ($p<0.0001$), demonstrating that the foundation model’s adaptation, anchored by the specialized loss penalty, provided superior spatial generalization for discrete object extraction in out-of-domain clinical scenarios. Both models exhibited similar Absolute Object Count Errors on the KPMP dataset (LoRA median: 4.0; nnU-Net median: 5.0, $p=0.0705$), but instance F1 divergence is explained by pure hallucinations, see 3.4.

### *3.4. Diagnostic Error Profiling: Fragmentation versus Hallucination*

To definitively isolate the mechanistic failures driving the significant divergence in out-of-domain Instance F1-scores, a targeted diagnostic analysis of all FP predictions was conducted on the human KPMP cohort. Unmatched predictions were strictly partitioned into Partial Overlap errors (structural fragmentation and insufficient masks) and Zero Overlap errors (pure contextual hallucinations).

The analysis of Partial Overlap errors revealed that both architectures experienced a comparable degree of structural fragmentation when adapting to the unfamiliar human tissue (Figure 7A). Across the entire 50-crop human dataset, the LoRA SAM-3 model generated a total of 49 fragmented/insufficient instances, while nnU-Net generated 40 (Figure 7A). A Wilcoxon signed-rank test confirmed that this slight variance was not statistically significant ($p=0.3194$). Therefore, topological fracturing was not the primary driver of nnU-Net’s performance degradation.

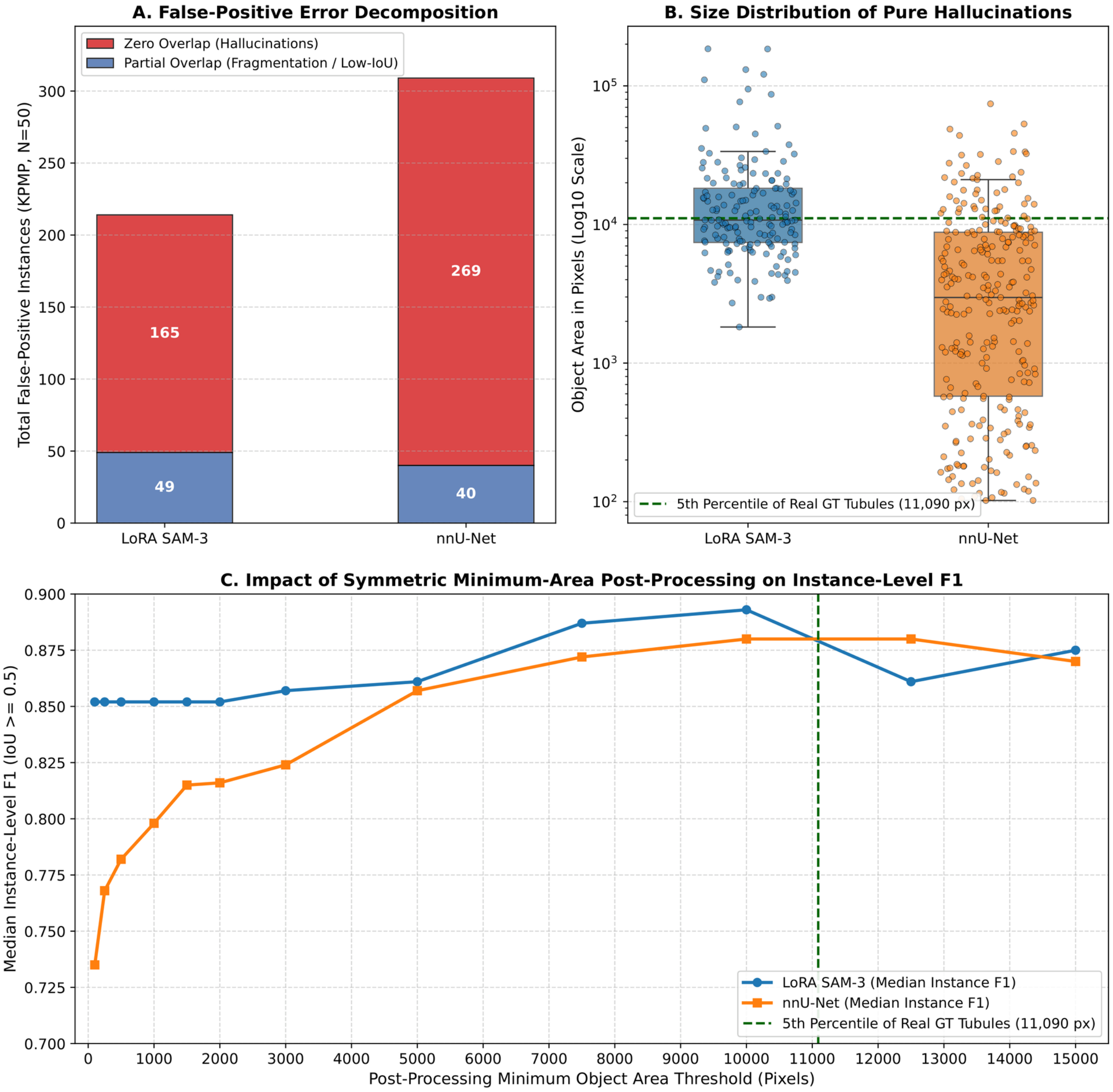

**Figure 7. Diagnostic false-positive error profiling and post-processing size sensitivity on the external human KPMP cohort (**N=50 crops). **(A)** Decomposition of unmatched false-positive predictions into partial-overlap errors ($0<IoU<0.5$; structural fragmentation or insufficient coverage, blue) and zero-overlap errors ($IoU=0$; pure contextual hallucinations, red). Partial-overlap counts were comparable between architectures (49 vs. 40, $p=0.3194$), whereas LoRA SAM-3 generated significantly fewer zero-overlap predictions than nnU-Net (165 vs. 269, $p<0.0001$). **(B)** Spatial area distribution (pixels, $\log_{10}$ scale) of individual zero-overlap predictions for LoRA SAM-3 (n=165) and nnU-Net (n=269) relative to the $5^{th}$ percentile of annotated ground-truth (GT) tubules (11,090 pixels, green dashed line). LoRA SAM-3 produced no false-positive instances smaller than 1,500 pixels, whereas nnU-Net generated 104 small stromal false positives between 100 and 1,500 pixels (Mann–Whitney U $p<0.0001$). **(C)** Sensitivity of median Instance-Level F1-score ($IoU \geq 0.5$) to symmetric minimum-area post-processing thresholds (100–15,000 pixels). LoRA SAM-3 maintained stable instance-level performance without size tuning, whereas filtering small connected components (≥3,000–5,000 pixels) progressively improved nnU-Net’s Instance F1 to match LoRA SAM-3 before thresholds exceeding the $5^{th}$ percentile of real GT tubules (>11,090 pixels) began removing true biological instances.

Conversely, the Zero Overlap analysis identified the cause of nnU-Net’s reduced instance-level reliability. The fully convolutional baseline exhibited a severe vulnerability to background textures, generating a massively higher rate of pure contextual hallucinations (falsely labeling non-tubular background stroma and artifacts as biological target structures)(Figure 7A). In stark contrast, the LoRA SAM-3 framework heavily suppressed these background hallucinations. Statistical testing confirmed a highly significant difference in hallucination rates between the two architectures (Wilcoxon signed-rank test $p<0.0001$). This finding demonstrates that the parameter-efficient adaptation of the foundation model, together with the custom loss penalties, successfully embedded pretrained representations that prevented the spurious activations seen in the standard CNN.

**3.4.1 Size Distribution of Hallucinations and Post-Processing Sensitivity:** To investigate why the substantial difference in zero-overlap false positives (165 for LoRA SAM-3 vs. 269 for nnU-Net) coexisted with nearly identical global pixel-level Dice scores (0.938 vs. 0.934), the spatial area distribution of all unmatched zero-overlap objects was analyzed alongside the 586 Ground-Truth (GT) human tubules (median GT area: 36,737 pixels [2,332.9 $\mu m^2$](Figure 7B); 5th–95th percentile: 11,090–154,954 pixels). Individual zero-overlap predictions generated by nnU-Net were significantly smaller than those produced by LoRA SAM-3 (median: 2,973 pixels [188.8 $\mu m^2$], IQR: 577–8,793 vs. LoRA median: 10,753 pixels [682.9 $\mu m^2$], IQR: 7,421–18,242; Mann–Whitney U $p<0.0001$). Consequently, total zero-overlap false-positive area per crop remained small for both architectures, representing <4% of total image area, and was lower for nnU-Net than for LoRA SAM-3 (median: 19,644 vs. 37,497 pixels/crop, paired Wilcoxon $p=0.0010$), explaining why global pixel overlap remained unaffected (Supplementary Table 2).

A symmetric post-processing sensitivity analysis across minimum object-area thresholds (100 to 15,000 pixels; Figure 7C) revealed distinct architectural behaviors. LoRA SAM-3 produced zero false-positive objects smaller than 1,500 pixels, maintaining a stable median Instance-Level F1 of 0.852 across 100–2,000 pixel cutoffs. Conversely, 104 of nnU-Net’s 269 zero-overlap false positives were small connected components between 100 and 1500 pixels. Filtering objects below 1,500 pixels equalized total zero-overlap counts between models (165 vs. 165, $p=0.8077$), though LoRA SAM-3 retained a statistically significant advantage in Instance-Level F1 (0.852 vs. 0.815, $p=0.0285$). Increasing the post-processing size threshold to 3,000 and 5,000 pixels eliminated nnU-Net’s intermediate-sized stromal false positives, raising nnU-Net’s median Instance-Level F1 to 0.824 ($p=0.4495$) and 0.857 (vs. 0.861 for LoRA SAM-3, $p=0.7498$), respectively. LoRA SAM-3 retained a statistically significant advantage in Instance-Level F1 across all thresholds from 100 to 1,000 pixels both before and after multiple-testing correction ($p \leq 0.0032$, $p_{\text{Holm}} \leq 0.0160$), transitioned at 1,500 pixels (0.852 vs. 0.815, unadjusted $p=0.0285$, $p_{\text{Holm}}=0.1140$), and converged with nnU-Net at 3,000 pixels (0.857 vs. 0.824, unadjusted $p=0.4495$) and 5,000 pixels (0.861 vs. 0.857, unadjusted $p=0.7498$)(Supplementary Table 2).

## *3.5. Computational Efficiency, Inference Latency, and Deployment Breakeven*

Beyond diagnostic accuracy, the viability of integrating foundation models into clinical pathology workflows is strictly governed by computational throughput. While parameter-efficient fine-tuning significantly reduces the initial training burden, transformers generally exhibit higher inference latency than fully convolutional sliding-window architectures. To establish a practical deployment guideline, a comparative time-efficiency analysis was conducted between the two models using the same GPU.

In the training phase, the LoRA SAM-3 model demonstrated a massive computational advantage, achieving robust convergence in approximately 1.5 hours. In contrast, the fully convolutional nnU-Net baseline required over 14 hours of dedicated GPU compute to complete its 1,000-epoch schedule, a nearly 9-fold increase in training overhead.

However, during inference on the 50-crop KPMP test cohort, nnU-Net’s native convolutional sliding-window architecture proved significantly faster. nnU-Net achieved an average inference latency of approximately 45 milliseconds per uncompressed $1024 \times 1024$ pixel WSI crop. The LoRA SAM-3 framework, bypassing the base model's exhaustive AMG pipeline via direct prompt-invariant queries, achieved an average latency of 282 milliseconds per crop (a processing throughput of roughly 3.5 crops per second).

Because LoRA possesses a 1-time training time advantage but a sustained inference time penalty, a mathematical breakeven point dictates optimal model selection. Assuming a standard clinical needle-core biopsy WSI scanned at 40× magnification comprises approximately $10^8$ tissue pixels, exhaustive evaluation requires roughly 95 non-overlapping 1024×1024 crops. Based on the calculated $\Delta_{\text{training_time}}$ and $\Delta_{\text{inference_time}}$, the cumulative time investment of both pipelines intersects at approximately 1,926 WSIs when processed without inference overlap, or 481 WSIs when utilizing a 50% spatial overlap strategy.

## 4. Discussion

In this study, LoRA-adapted SAM-3 and nnU-Net achieved broadly comparable pixel-level segmentation performance for renal tubules, but their behavior diverged when predictions were evaluated as individual objects and under external domain shift. On the human KPMP cohort, LoRA SAM-3 showed higher instance-level F1 and substantially fewer predictions with no overlap with any annotated tubule, despite similar overlap-based performance. These findings suggest that, under the evaluated conditions, the principal difference between the models was not simply foreground coverage, but how that coverage was partitioned into biologically interpretable objects. The comparison is particularly informative because nnU-Net is a strong self-configuring biomedical-segmentation baseline rather than a minimally optimized conventional network (Isensee et al., 2021), whereas SAM-3 represents a substantially different foundation-model paradigm adapted with low-rank updates (Carion et al., 2026; Hu et al., 2022; Kirillov et al., 2023).

Pixel-level Dice and IoU quantify regional agreement but do not determine whether individual structures are correctly detected, separated, or hallucinated. This distinction is important for densely packed renal tubules: a prediction can retain substantial pixel overlap while merging adjacent tubules, fragmenting one tubule into several components, or introducing additional false-positive objects. Contemporary recommendations therefore emphasize selecting metrics according to the scientific task and reporting complementary pixel-, boundary-, and object-level measures rather than treating a single overlap score as sufficient (Maier-Hein et al., 2024; Reinke et al., 2024 ). The divergence between pixel-level and instance-level results extends the perspective provided by earlier SAM-adaptation studies (Wu et al., 2025). Medical SAM Adapter reported strong Dice, IoU, and HD95 performance across diverse semantic segmentation tasks but did not evaluate matched-object F1 or object-level error profiles (Wu et al., 2025). In the present study, comparable Dice/IoU alongside higher external instance-level F1 for LoRA SAM-3 indicates that the advantage was concentrated at the object level. The error analysis further refines this interpretation. Partial-overlap errors were similar between models (49 for LoRA SAM-3 and 40 for nnU-Net ) and did not differ significantly, whereas zero-overlap false-positive objects (hallucinations) were less frequent for LoRA SAM-3 than for nnU-Net (165 versus 269). Thus, the external instance-level difference was associated primarily with suppression of entirely spurious objects rather than a clear reduction in fragmentation.

The practical significance of this distinction lies in what tubular segmentation is intended to support. Tubular dilation and atrophy are established markers of kidney injury but are still graded largely semiquantitatively (Hölscher et al., 2025). The quantitative alternatives (per-tubule area, epithelial thickness and tubular density per unit cortex) all require correct instance detection in addition to correct foreground area (Bouteldja et al., 2021). Spurious objects would inflate any count- or density-based measure while leaving global Dice essentially unchanged.

External testing introduced several simultaneous shifts, including species, cohort, tissue context, acquisition source, and potentially staining and scanner characteristics. Such variation is well recognized in computational pathology, where changes in tissue preparation, staining, imaging devices, institutions, and biological populations can reduce performance on unseen data; no single domain-generalization strategy is uniformly effective across tasks (Jahanifar et al., 2025). The KPMP cohort provides a relevant human test resource because KPMP was established as a multicenter initiative integrating traditional and digital pathology with molecular and clinical characterization of kidney tissue (de Boer et al., 2021), and its kidney atlas encompasses healthy and injured tubular states and spatial tissue niches (Lake et al., 2023). Renal-histology studies have previously demonstrated that automated segmentation can generalize across stains, laboratories, disease models, or species, but also show that performance depends on tissue condition and acquisition context (Bouteldja et al., 2021; Jayapandian et al., 2021). Accordingly, the present external results support cross-domain potential on this KPMP cohort, but they do not establish general robustness to all human populations, laboratories, stains, scanners, or disease distributions.

The behavior of the foundation model should also be interpreted in the context of adaptation rather than assumed zero-shot competence. SAM was originally developed as a promptable segmentation model using large-scale natural-image pretraining (Kirillov et al., 2023), and SAM-3 extends this family toward promptable concept segmentation and instance identification (Carion et al., 2026). However, systematic evaluations in medical imaging and digital pathology have found strongly task-dependent zero-shot performance, particularly for weak boundaries, ambiguous targets, small structures, and dense instances (Deng et al., 2025; Huang et al., 2024; Mazurowski et al., 2023). The poor performance of unadapted SAM-3 in the present porcine evaluation is therefore consistent with the need for domain-specific adaptation. MedSAM and related work demonstrate that task- or domain-adapted SAM representations can substantially improve medical segmentation across heterogeneous datasets (Ma et al., 2024). LoRA provides a general parameter-efficient mechanism by freezing pretrained weights and learning low-rank updates, thereby reducing the number of trainable parameters and the associated adaptation burden (Hu et al., 2022). In this experiment, LoRA adaptation was associated with rapid training and favorable external object-level behavior; however, the design does not demonstrate that LoRA itself caused the external advantage, nor that reduced trainable parameter count inherently confers domain robustness.

A similar constraint applies to interpretation of the custom structural regularization term. The current experiment jointly changed the model family, adaptation strategy, loss formulation, prediction representation, and post-processing relative to nnU-Net. Consequently, the observed difference cannot be assigned specifically to the structural regularizer or to LoRA. This distinction is supported by TopoLoRA-SAM study, which combined encoder LoRA, a spatial adapter, and validated differentiable clDice supervision (Khazem, 2027). In controlled component analyses, that study identified LoRA as the largest contributor, whereas topology-aware supervision produced a smaller and weight-sensitive contribution; its DRIVE loss-weight experiment showed that moderate clDice weighting performed best and excessive weighting degraded performance (Khazem, 2027). TopoLoRA-SAM did not compare its system with nnU-Net, and its retinal-vessel findings should not be transferred directly to renal histology. Nevertheless, its ablation design illustrates the evidence required for causal attribution. The original clDice method specifically relies on differentiable soft skeletonization and was developed to encourage centerline agreement and connectivity in tubular structures (Shit et al., 2021). For the present study, the defensible interpretation is therefore that the complete LoRA SAM-3 configuration, including adaptation, loss, decoding, and post-processing, was associated with the observed performance profile.

The computational results reveal a complementary rather than uniformly favorable efficiency profile. LoRA SAM-3 required approximately 1.5 h of training compared with approximately 14 h for nnU-Net, but inference was slower at approximately 282 ms rather than 45 ms per $1024 \times 1024$ crop. Using these rounded timings, a simplified calculation with approximately 95 non-overlapping crops per WSI in a needle-core biopsy gives a training–inference breakeven near 2,000 WSIs. If 50% overlap is applied in both axes during inference and is approximated as a fourfold increase in crop count, the corresponding point is near 500 WSIs. These values are illustrative scenario calculations, not universal deployment thresholds: they exclude edge effects, tissue-area variation, I/O, preprocessing, post-processing, batching, model loading, hardware utilization, repeated adaptation or quality-control costs. They nonetheless clarify the practical trade-off. LoRA SAM-3 may be attractive when models must be adapted repeatedly to new cohorts or protocols, whereas nnU-Net’s faster inference may remain preferable for stable, high-volume processing. Reduced trainable parameter count lowers adaptation burden, but it does not imply that the complete foundation-model pipeline will have lower inference latency (Hu et al., 2022; Isensee et al., 2021).

We did not perform a dedicated training-set ‘size’ analysis because data/annotation efficiency was outside the principal scope of this study. However, Nagaraju et al. recently evaluated LoRA-adapted MedSAM3 using 1, 2, 5, and 10 annotated CT and MRI cases and reported diminishing average gains near the 10-case setting (Nagaraju et al., 2026). These findings provide complementary evidence for low-data adaptation, but they should not be extrapolated directly to renal histology.

Several limitations are associated with these findings. First, the in-domain porcine test set comprised only ten evaluated crops extracted across five WSIs (two crops per slide); although cluster-adjusted sensitivity testing confirmed all in-domain statistical conclusions, the small number of independent slides still limits statistical power for detecting subtle in-domain differences. Second, selection of tubule-rich regions may overestimate performance relative to exhaustive WSI analysis containing cortex, medulla, capsule, vessels, glomeruli, artifacts, and sparsely tubular regions. Furthermore, nnU-Net generated a semantic output that was converted into objects, whereas SAM-3 produced instance-oriented predictions with different thresholds and non-maximum suppression; some observed differences may therefore reflect output representation or post-processing asymmetry rather than model architecture alone. Finally, evaluation was performed on sampled crops rather than exhaustive WSIs, so slide-level sensitivity, false-positive burden, processing time, and operational failure modes remain uncertain.

Hallucination was defined technically as zero overlap with GT. However, GT itself is not absolute at crop edges. Truncated tubules showing only a small epithelial fragment without a visible lumen are often ambiguous and were excluded by human annotators, whereas it’s possible that both models matched the epithelial texture and predicted tubule. Consequently, a subset of zero-overlap FPs likely represents GT incompleteness rather than true FPs. Since both models were evaluated against the same GT, the relative difference [nnU-Net 269 vs LoRA 165] remains valid, but absolute hallucination counts overestimate true error. Future blinded review of FP samples is needed to separate plausible edge tubules from genuine stromal hallucinations.

Size analysis demonstrated that LoRA SAM-3 produced no zero-overlap instances below 1,500 pixels, whereas nnU-Net’s semantic connected-component conversion generated 104 small stromal false positives (100–1,500 pixels) under domain shift. When an explicit minimum-area filter (≥3,000–5,000 pixels) was applied symmetrically to both models, nnU-Net’s instance-level F1 converged with that of LoRA SAM-3 (0.857 vs. 0.861 at 5,000 pixels), indicating that while foundation-model query decoding provides built-in scale regularization, conventional semantic CNNs can reach comparable object-level accuracy if paired with domain-calibrated size filtering. Furthermore, the observation that both models converged to ~165 larger zero-overlap predictions whose median area (10,753 pixels for LoRA SAM-3) closely matched the $5^{th}$ percentile of annotated GT tubules (11,090 pixels) strongly supports the interpretation that these larger unmatched predictions primarily reflect unannotated border-truncated tubules rather than random stromal noise. These size-sensitivity findings also offer a practical guideline for selecting between semantic CNNs and instance-adapted foundation models in digital pathology. In the present cohort, symmetric size filtering (≥3,000–5,000 pixels) successfully equalized nnU-Net’s instance-level F1 with that of LoRA SAM-3 (Figure 7C) because a wide scale separation existed between nnU-Net’s false positives (median: 2,973 pixels) and intact ground-truth tubules ($5^{th}$ percentile: 11,090 pixels). However, because pixel-level CNN false positives are governed by the spatial extent of confounding stromal or vascular textures rather than an explicit object-scale prior, post-hoc size filtering relies entirely on this scale margin. In clinical scenarios where true target structures are small in size, such as peritubular capillaries or cell nuclei, the size distribution of true biological instances would directly overlap the 500–5,000 pixel false-positive regime. Under such conditions, aggressive size thresholding would inevitably sacrifice sensitivity by deleting true small structures, making the intrinsic instance-level discrimination of foundation models like LoRA SAM-3 particularly advantageous.

A controlled ablation should compare the default LoRA loss function, the current custom structural regularization term, and a validated clDice implementation while holding architecture, initialization, sampling, augmentation, optimization, decoding, and post-processing fixed. This would separate the contributions of parameter-efficient adaptation and loss design more convincingly and determine whether any structural effect is reproducible rather than configuration-specific (Khazem, 2027; Maier-Hein et al., 2024; Reinke et al., 2024; Shit et al., 2021). Similarly, future work could explore hybridizing nnU-Net’s automated preprocessing heuristics with foundation-model adaptation. While CNN-specific preprocessing must be adapted carefully to avoid shifting inputs away from the distribution expected by SAM-3’s frozen pretrained vision encoder, integrating nnU-Net-style contrast adjustments or intensity augmentations ahead of LoRA fine-tuning could further harmonize the input pipelines across architectures.

The present comparison was designed to test parameter-efficient SAM-3 adaptation against nnU-Net as a strong, self-configuring task-specific reference, while Base SAM-3 provided a within-family zero-shot baseline. We did not experimentally evaluate other transformer-based or medically adapted foundation segmenters, such as UNETR, Swin UNETR, TransUNet, MedSAM, or Medical SAM Adapter. This limits architectural generalization: the observed results should not be interpreted as evidence that these untested approaches would perform less well on renal-tubule segmentation. Recent work has also shown that SAM-derived representations can complement rather than simply replace nnU-Net; Li et al. reported improved nnU-Net performance by incorporating features from a pretrained SAM in a plug-and-play framework (Li et al., 2025). Moreover, differences in prompting, semantic-versus-instance output representation, decoding, and post-processing would need to be controlled for a direct comparison.

## 5. Conclusion

Overall, these results support LoRA-adapted SAM-3 as a promising alternative to nnU-Net for renal-tubule segmentation when object-level behavior under domain shift and rapid adaptation are important. They do not establish broad superiority: nnU-Net remained competitive at pixel level and was substantially faster at inference. The most informative finding is the coexistence of similar regional overlap with different external instance-level error profiles, particularly fewer entirely spurious objects for LoRA SAM-3. Future work should prioritize multicenter and exhaustive WSI evaluation, matched semantic-to-instance post-processing, repeated-seed loss ablations, and prospective assessment of compute and quality-control costs. Together, these steps would establish whether the observed external object-level advantage is reproducible and operationally meaningful.

Furthermore, our computational breakeven analysis establishes clear, pragmatic guidelines for real-world clinical deployment. Driven by a 9-fold reduction in training overhead, the LoRA architecture proves computationally optimal for agile research environments and small-to-medium institutional cohorts (<400 WSIs) where frequent model retraining is necessitated by variations in stains, scanners, or tissue protocols. Conversely, the 6-fold faster inference velocity of the CNN baseline solidifies its ongoing utility in static, mass-production environments processing massive multi-center WSI repositories. Ultimately, this work validates that adapted foundation models can bridge the gap between rapid prototyping and clinical-grade morphological extraction, paving the way for more resilient AI diagnostic tools in nephropathology.

**Figure Captions**

## Author contributions: CrediT

**Aryo Zare**: Conceptualization, Project administration, Methodology, Software, Formal analysis, Validation, Visualization, Data Curation, Investigation, Writing the Original Draft. **Emil Mededovic**: Conceptualization, Methodology, Validation, Investigation, Writing Review & Editing, **Jan-Theile Suhren**: Validation, Investigation, Writing Review & Editing, **Johannes Stegmaie**: Methodology, Validation, Investigation, Writing Review & Editing, **René H. Tolba**: Project administration, Supervision, Validation, Investigation, Writing Review & Editing, Funding acquisition, Resources, **Lisa Ernst**: Project administration, Supervision, Validation, Investigation, Writing Review & Editing, Funding acquisition, Resources.

## Ethics statement

This study is a retrospective, purely histological analysis and involved no additional animal procedures. The porcine renal tissue analysed here was obtained from archived material collected during previously completed experiments at the Institute for Laboratory Animal Science and Experimental Surgery, RWTH Aachen University. Those experiments were authorised by ‘Landesamt für Verbraucherschutz und Ernährung’ Nordrhein-Westfalen (LAVE) Recklinghausen, Germany, under licence number 81-2018.A051. All procedures complied with the German Animal Welfare Act (Tierschutzgesetz) and with EU Directive 2010/63/EU on the protection of animals used for scientific purposes, and were conducted according to the Guide for the Care and Use of Laboratory Animals and the 3R principle.

The human renal biopsy whole-slide images were obtained from the open-access repository of KPMP (de Boer et al., 2021). These data are fully de-identified and were collected by KPMP under its own ethical approvals and participant consent procedures.

**Data and Code Availability:** The custom LoRA adaptation framework for SAM-3 and all evaluation and statistical analysis scripts are publicly available on GitHub at (https://github.com/Aryo-Zare/SAM3-Medical-LoRA)(commit hash: f131db4) and (https://github.com/Aryo-Zare/RT_SAM3-LoRA_vs_nnU-Net__v2). The curated porcine PAS dataset (1024×1024 px crops and human QuPath GeoJSON/COCO annotations), external human KPMP tubular annotations, IOA annotations, serialized instance prediction arrays (.npy), trained model weights (LoRA SAM-3 and 2D nnU-Net), and extracted statistical metric tables (.csv) are archived on Zenodo at (https://doi.org/10.5281/zenodo.23763689). Raw human biopsy whole-slide images are publicly accessible through the Kidney Precision Medicine Project (KPMP) repository (https://atlas.kpmp.org).

**Funding:** This work was supported by the German Research Foundation (DFG, Deutsche Forschungsgemeinschaft) grant numbers ER1095/9-1 and TO542/9-1.

**Declaration of generative AI and AI-assisted technologies in the manuscript preparation process**

During the preparation of this work, the authors primarily used Google Gemini (including Deep Research), alongside occasional use of Microsoft Copilot (Researcher agent) and Meta AI, to assist with background literature searches, technical discussions, drafting and refining Python scripts for data processing and figure generation, and improving the structure and language of the manuscript text. All scripts were locally executed, tested, and verified by the authors in the Spyder-IDE, and all cited references and quantitative outputs were manually cross-checked against primary sources and experimental data. After using these tools and services, the authors reviewed and edited the content as needed and take full responsibility for the content of the published article.

## Declaration of competing interest

The authors declare that they have no known competing financial interests or personal relationships that could have appeared to influence the work reported in this paper.

## Supplementary material

**Supplementary Figure 1. Failure of naive text-prompting for specialized histological structures.** Evaluation of the frozen Base SAM-3 architecture using the FindQueryLoaded API with the explicit text prompt "tubule." Panels show the raw PAS image, the human-curated ground truth, the unadapted text-prompted SAM-3 output, and LoRA SAM-3 output. Contextual prompting via generalized text queries resulted in a complete semantic failure, yielding disorganized, non-biological pixel distributions (a "splash of paint" artifact) across the tissue spaces. This failure establishes the absolute necessity of targeted fine-tuning (LoRA) for adapting foundation models to the specialized domain vocabulary of clinical digital pathology.

**Supplementary Table 1. LoRA Configuration Parameters.** Hyperparameters and structural settings utilized for the Low-Rank Adaptation (LoRA) of the Segment Anything Model 3 (SAM-3) backbone, detailing the rank matrices and targeted attention blocks. LoRA adaptation configuration retained from base implementation (https://github.com/Sompote/SAM3_LoRA).

**Supplementary Table 2. Summary of Statistical Tests for Figure 7.** Breakdown of statistical tests results for Figure 7.